\documentclass{IEEEtaes}

\usepackage{amsmath}
\usepackage{amssymb}
\usepackage{graphicx}
\usepackage{textcomp}
\usepackage{tikz}
\usetikzlibrary{arrows.meta, positioning, shapes.geometric}

\jvol{XX}
\jnum{XX}
\jmonth{XXXXX}
\paper{XXXXXXX}
\pubyear{2026}
\doiinfo{TAES.2026.Doi Number}

\begin{document}

\title{A High-Fidelity Radar Signal Simulator for LEO Space Surveillance}

\author{Denis Cutajar}
\affil{Institute of Space Sciences and Astronomy (ISSA), University of Malta, Msida, MSD 2080, Malta}

\author{Alessio Magro}
\affil{Institute of Space Sciences and Astronomy (ISSA), University of Malta, Msida, MSD 2080, Malta}

\author{Germano Bianchi}
\affil{Istituto Nazionale di Astrofisica -- Istituto di Radioastronomia (INAF), Bologna, 40129, Italy}

\author{Marco Felice Montaruli}
\affil{Department of Aerospace Science and Technology, Politecnico di Milano, 20156 Milano, Italy}

\author{Pierluigi Di Lizia}
\affil{Department of Aerospace Science and Technology, Politecnico di Milano, 20156 Milano, Italy}

\author{Mauro Massari}
\affil{Department of Aerospace Science and Technology, Politecnico di Milano, 20156 Milano, Italy}

\author{Maria Alessandra De Luca}
\affil{Department of Aerospace Science and Technology, Politecnico di Milano, 20156 Milano, Italy}

\author{Giovanni Naldi}
\affil{Istituto Nazionale di Astrofisica -- Istituto di Radioastronomia (INAF), Bologna, 40129, Italy}

\author{Giuseppe Pupillo}
\affil{Istituto Nazionale di Astrofisica -- Istituto di Radioastronomia (INAF), Bologna, 40129, Italy}

\author{Kristian Zarb Adami}
\affil{University of Oxford, Oxford, UK, and Institute of Space Sciences and Astronomy (ISSA), University of Malta, Msida, MSD 2080, Malta}

\author{Iman Farhat}
\affil{Department of Physics, University of Malta, Msida, MSD 2080, Malta}

\author{Miguel Andrea Zammit}
\affil{Institute of Space Sciences and Astronomy (ISSA), University of Malta, Msida, MSD 2080, Malta, and LOQUS Business Intelligence, San \noexpand\.{G}wann, SGN 3000, Malta}

\receiveddate{This work has been submitted to the IEEE for possible publication. Copyright may be transferred without notice, after which this version may no longer be accessible.
This work was supported in part by the Xjenza Malta SMARTIES project.}

\corresp{(Corresponding author: Denis Cutajar.)}

\authoraddress{Denis Cutajar and Alessio Magro are with the Institute of Space Sciences and Astronomy (ISSA), University of Malta, Msida, MSD 2080, Malta (e-mail: denis.cutajar@um.edu.mt; alessio.magro@um.edu.mt). Germano Bianchi, Giovanni Naldi, and Giuseppe Pupillo are with the Istituto Nazionale di Astrofisica -- Istituto di Radioastronomia (INAF), Bologna, 40129, Italy (e-mail: gbianchi@ira.inaf.it; gnaldi@ira.inaf.it; gpupillo@ira.inaf.it). Marco Felice Montaruli, Pierluigi Di Lizia, Mauro Massari, and Maria Alessandra De Luca are with the Department of Aerospace Science and Technology, Politecnico di Milano, 20156 Milano, Italy (e-mail: marcofelice.montaruli@polimi.it; pierluigi.dilizia@polimi.it; mauro.massari@polimi.it; mariaalessandra.deluca@polimi.it). Kristian Zarb Adami is with the University of Oxford, Oxford, UK, and the Institute of Space Sciences and Astronomy (ISSA), University of Malta, Msida, MSD 2080, Malta (e-mail: kristian.zarb-adami@um.edu.mt). Iman Farhat is with the Department of Physics, University of Malta, Msida, MSD 2080, Malta (e-mail: iman.farhat@um.edu.mt). Miguel Andrea Zammit is with the Institute of Space Sciences and Astronomy (ISSA), University of Malta, Msida, MSD 2080, Malta, and LOQUS Business Intelligence, San \.{G}wann, SGN 3000, Malta (e-mail: mzamm33@um.edu.mt).}

\supplementary{Color versions of one or more of the figures in this article are available online at \href{http://ieeexplore.ieee.org}{http://ieeexplore.ieee.org}.}

\markboth{CUTAJAR ET AL.}{RADAR SIGNAL SIMULATOR FOR LEO SURVEILLANCE}
\maketitle

\begin{abstract}
We present a high-fidelity radar signal simulator that generates synthetic Low Earth Orbit (LEO) object echoes at the antenna level for injection into real-time radar processing pipelines. Given a target's orbital elements, the simulator propagates its trajectory, computes per-antenna geometric delays and bistatic Doppler shift, and synthesises phase- and amplitude-modulated complex voltage streams using the bistatic radar equation and antenna gain patterns derived from electromagnetic simulation. Unlike prior approaches that superimpose idealised tracks onto already-processed spectrogram data, this simulator derives every synthetic echo from first principles at the raw signal level, so that its Doppler evolution, crossing time, and signal-to-noise ratio (SNR) profile are physically consistent with a real detection. The simulator was developed for BIRALES (Bistatic Radar for LEO Survey), but all instrument-specific parameters are set through configuration files, so it can be applied to any phased-array or single-element continuous-wave radar with known geometry. We validate the signal chain quantitatively at each stage: measured SNR follows the radar-equation prediction to within 3 dB at each beam's peak, propagated Doppler and angular position agree with a separately developed orbital simulator, and multi-beam pointing illuminates beams in the correct order along both the declination and hour-angle axes. Each track is generated from the target's orbit, so it carries exact ground-truth labels, which makes it possible to build large, physically grounded datasets for training and benchmarking supervised detection algorithms.
\end{abstract}


\section{Introduction}

Space Surveillance and Tracking (SST) supports satellite protection and collision avoidance in an increasingly crowded Low Earth Orbit (LEO). Roughly 40\,000 objects are currently tracked by space surveillance networks, of which about 11\,000 are active payloads, while the population of debris larger than 1 cm, already large enough to cause catastrophic damage, is estimated at over 1.2 million~\cite{esa_ser2025}. Radar operates in all weather and at any hour, and so can monitor non-cooperative objects continuously. Phased arrays add wide coverage and beam steering through digital beamforming.

However, the development and benchmarking of radar processing pipelines are limited by the scarcity of real radar data. Observational opportunities are constrained by scheduling conflicts, instrument downtime, and the limited number of suitable target passes. Critical edge cases such as low-signal-to-noise-ratio (SNR) events, ambiguous detections, or rare orbital geometries are often under-represented in campaign data, which limits the ability to validate detection algorithms or train supervised models that require large volumes of labelled data.

We address this gap with a radar signal simulator that produces raw, antenna-level in-phase and quadrature (IQ) voltage streams for synthetic LEO targets, modelling delay, Doppler shift, direction-dependent gain, and target reflectivity from orbital geometry and system configuration. The work has five related purposes:

\begin{itemize}
  \item \textbf{End-to-end pipeline verification.} The simulator injects at the antenna level and produces output in the same format as the live receiver, so a synthetic target can be pushed through the entire processing chain, which exercises the same code path as a real observation.
  \item \textbf{Stress-testing and regression testing.} Since target geometry, radar cross section (RCS), and SNR are all known exactly, discrepancies between the expected and observed processing-chain output can be traced to the implementation. This has made the simulator a useful aid during the ongoing development of the BIRALES (Bistatic Radar for LEO Survey) processing chain, for example when refining the multi-beam pointing implementation.
  \item \textbf{Calibration and array-configuration testbed.} The injected signal and the calibration coefficients are known exactly, so the simulator can be used to develop and evaluate calibration algorithms and explore alternative array configurations, such as planned BIRALES upgrades.
  \item \textbf{Physically grounded labelled datasets.} Every synthetic track is derived from a real Two-Line Element (TLE) through the full radar equation and array response, so its labelled output is close to what a corresponding real pass would produce, at any volume required and with exact ground truth.
  \item \textbf{Multi-beam learning.} All beams are generated from the same trajectory, so the data can be used to train algorithms that take all beams as input and learn the relationship between simultaneously or sequentially illuminated beams to reconstruct a target's crossing path.
\end{itemize}

The first three are demonstrated in this paper (Section~\ref{sec:verification}); the last two are the subject of ongoing work.

\section{Related Work}
\label{sec:related}

Early experiments at the Medicina radio astronomy station in Italy demonstrated the feasibility of detecting space debris in both monostatic and bistatic radar configurations~\cite{pupillo2009, montebugnoli2010}.

\begin{figure}[h]
  \centering
  \includegraphics[width=\linewidth]{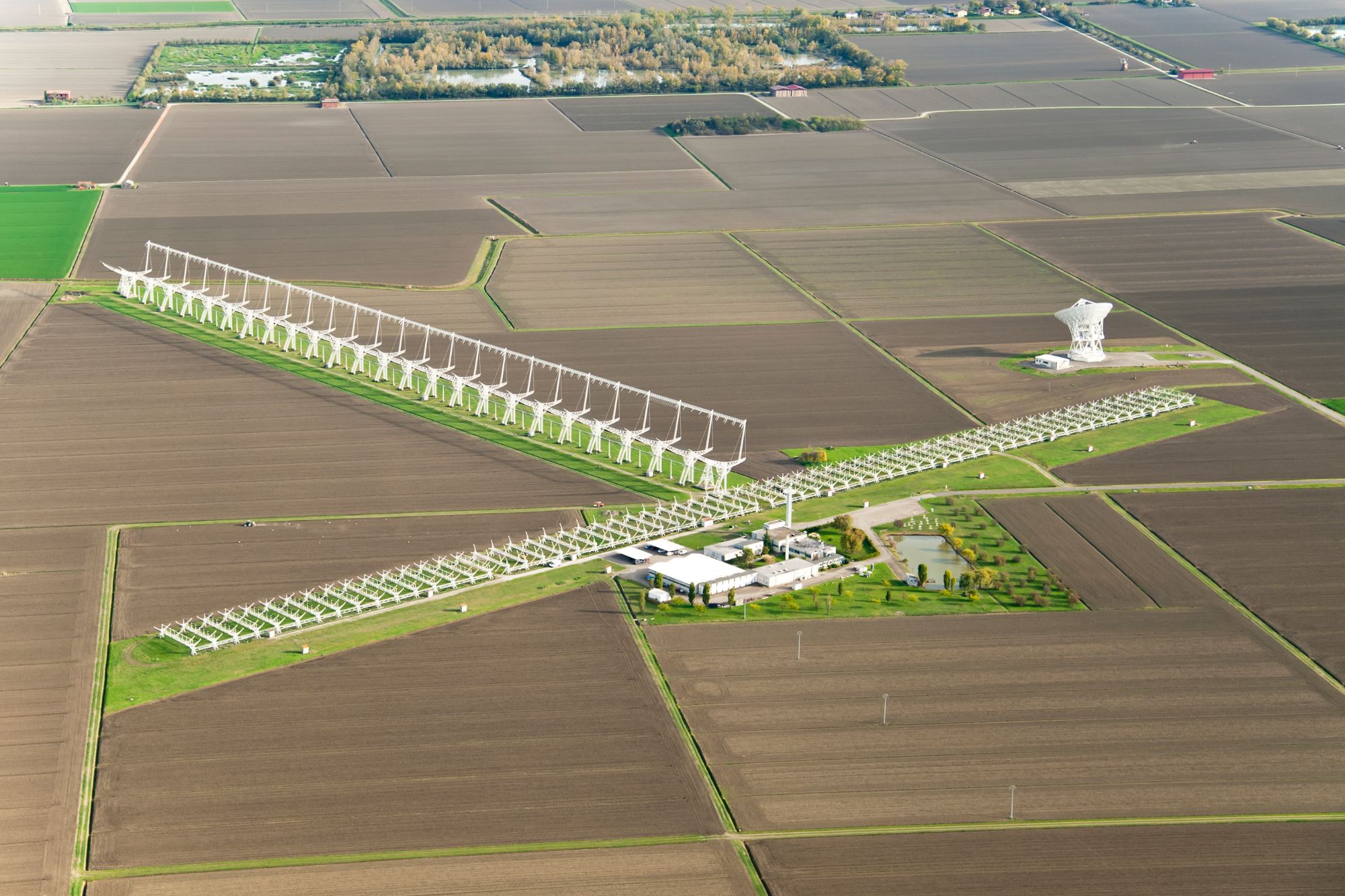}
  \caption{The Medicina radio astronomy station, Italy, showing the Northern Cross radio telescope with its north--south and east--west arms. The Northern Cross is the receiver in the BIRALES bistatic radar system. Image credit: Pietro Fabbri.}
  \label{fig:northern_cross}
\end{figure}

These led to the BIRALES system~\cite{Morselli2014}, a multi-beam phased-array radar optimised for debris tracking~\cite{diLizia2017}, which uses a section of the Northern Cross radio telescope in Medicina as its receiving array (Fig.~\ref{fig:northern_cross}). A companion software backend, PyBIRALES, was developed to handle real-time channelisation, beamforming, and detection in a modular fashion~\cite{cutajar2020}. BIRALES detections feed orbit determination~\cite{montaruli2022}.

The BIRALES processing chain has been extended through the MATER algorithm, which introduces adaptive beamforming to improve angular resolution and enables more robust track estimation from radar detections~\cite{Montaruli2024}. Subsequent work introduced the Multi-beam Streak Detection Strategy (MSDS) algorithm, an unsupervised method for identifying radar tracks~\cite{cutajar2023}. To benchmark MSDS against other detectors, that work painted synthetic tracks onto already beamformed, channelised spectrograms, using a fixed SNR, a constant Doppler rate, and a track length chosen independently of the field of view. Injection occurred after beamforming, so each beam's track was painted independently, with no link between beams and no variation with the beam's gain pattern. The painted tracks were also continuous, so they could not reproduce the brief drops in signal that occur when a target crosses a null in a beam's response~\cite{balanis2016antenna}.  The present simulator generates the signal at the antenna level and passes it through the full channelisation and beamforming chain, so its tracks reproduce these effects from the target's orbit and the array's response.

 As noted in~\cite{allworth2021transfer}, the scarcity of large, labelled datasets significantly limits the application of deep learning techniques to space object classification tasks, a limitation particularly acute in radar-based SST, where no signal-level datasets are publicly available.

Major radar installations such as GRAVES~\cite{th2005graves} and TIRA~\cite{klare2024tira} do not provide open access to signal-level data. Public tools such as ESA's MASTER~\cite{Flegel2009master} and the DISCOS catalogue~\cite{discos} focus on debris population modelling and object cataloguing; where simulators are available, they typically produce high-level observables such as Doppler shift or slant range from RCS and visibility windows. More recent work has trained deep-learning detectors on simulated radar imagery~\cite{massimi2024deeplearning}, but, as with the MSDS benchmark, that simulation operates on already-formed range-Doppler maps, so channelisation and beamforming are bypassed.

To the authors' knowledge, this is the first tool that generates physically grounded, labelled, antenna-level complex voltage streams for phased-array radar SST applications and is integrated with an operational processing pipeline. General-purpose element-level radar simulators exist (e.g., MATLAB's Radar Toolbox~\cite{matlabradartoolbox}), but are not built for direct injection into an operational SST processing pipeline, do not model the array's specific calibration path, and do not emit the time--frequency ground-truth labels supervised training requires.

\section{Simulator Architecture}
\label{sec:architecture}

The simulator is designed to replace the front-end data acquisition stage of a real radar system, and produces complex voltage data with the same structure, timing, and statistical properties as the output of physical antenna elements observing orbiting objects. It is a modular Python framework that interfaces directly with the PyBIRALES pipeline and feeds physically modelled signals in place of live receiver input, so downstream modules require no special handling of synthetic data. Section~\ref{sec:synthesis} details the signal-generation pipeline stage by stage.

A signal generator works with a receiver module, which describes the phased-array antenna layout, and a transmitter module, which describes the illuminator (frequency, position, and elevation). PyBIRALES allows the simulator to run either as the pipeline's first module, generating its own noise floor, or downstream of the live receiver, injecting synthetic signals directly into real background data so that a physically modelled target carries the instrument's actual noise characteristics. Output is written in the same format as the live PyBIRALES receiver: fixed-duration time slices (``blobs''), each with a known start and end time; within a blob, a target is injected only while inside the instrument's field of view.

Every instrument-specific parameter, namely antenna positions and grouping, receiver and transmitter location, carrier frequency, gain pattern, and calibration coefficients, is supplied through configuration files, so the simulator applies to any phased-array or single-element continuous-wave radar with known geometry and link-budget parameters. 

\subsection{Calibration}
\label{sec:calibration}

Real phased arrays require per-element calibration to correct amplitude and phase errors from electronics drift and manufacturing tolerances. BIRALES derives per-antenna complex calibration coefficients using StEFCal~\cite{salvini2014stefcal}, a statistically efficient calibration algorithm that, from the observation of a bright, known point source, solves for the coefficients that minimise the residual between the measured and modelled visibility matrix. The beamformer applies these coefficients to its steering weights before combining antenna signals.

The injected signal carries no instrumental gain error, so applying these coefficients directly would distort it. To compensate, the simulator multiplies each antenna's injected signal by the reciprocal of its calibration coefficient. The two operations cancel at the beamformer, so the output reflects the ideal signal while the calibration code path is still exercised.

Since the injected signal, array geometry, and true coefficients are all known exactly, the simulator can be used as a controlled testbed for calibration work that has traditionally required a real experimental campaign: comparing candidate calibration algorithms against a known-correct answer, or evaluating how a proposed array reconfiguration affects calibration and beamforming performance before committing to a hardware change. The beamformer works in the digital domain, so the elements can be grouped into different array configurations in software.

\section{Antenna Element and Array Pattern Modelling}
\label{sec:antenna_pattern}

Accurate, direction-dependent antenna gain shapes every synthesised echo: the amplitude of every injected echo scales with the array's response toward the target at each instant, so an inaccurate gain model would distort the SNR and beam-illumination behaviour the simulator is meant to reproduce. The radiation-pattern model was developed for BIRALES's 1N sector, one of several 8-cylinder groupings of the Northern Cross radio telescope (formerly BEST-2~\cite{montebugnoli2011}). Each cylinder feeds 4 receiver chains, each combining 16 dipoles, for 32 digital outputs per grouping. This 16-dipole group is the array \emph{element} throughout this paper, and its digitised output is one antenna-level signal stream; the two terms refer to the same physical unit. This model has not previously been described in the published literature. The array is a grid of nominally identical elements, so every element can be taken to behave the same way and the model separates the problem into two parts: the basic element (one 16-dipole receiver group), simulated once electromagnetically; and the full array response, synthesised analytically from that element pattern by pattern multiplication.

\subsection{Element Radiation Pattern via CST Simulation}

The full CAD geometry of the element was imported into CST Studio Suite\textsuperscript{\textregistered}~\cite{cststudio} and analysed with the Time Domain Solver, based on the Finite Integration Technique. Excitation was through a discrete port. Open boundaries, set to add space around the structure, emulated free-space radiation. The result is a simulated element radiation pattern $S_e(\alpha, \epsilon)$ over azimuth and elevation.

\subsection{Array Pattern via Pattern Multiplication}

\begin{figure}[h]
  \centering
  \includegraphics[width=\linewidth]{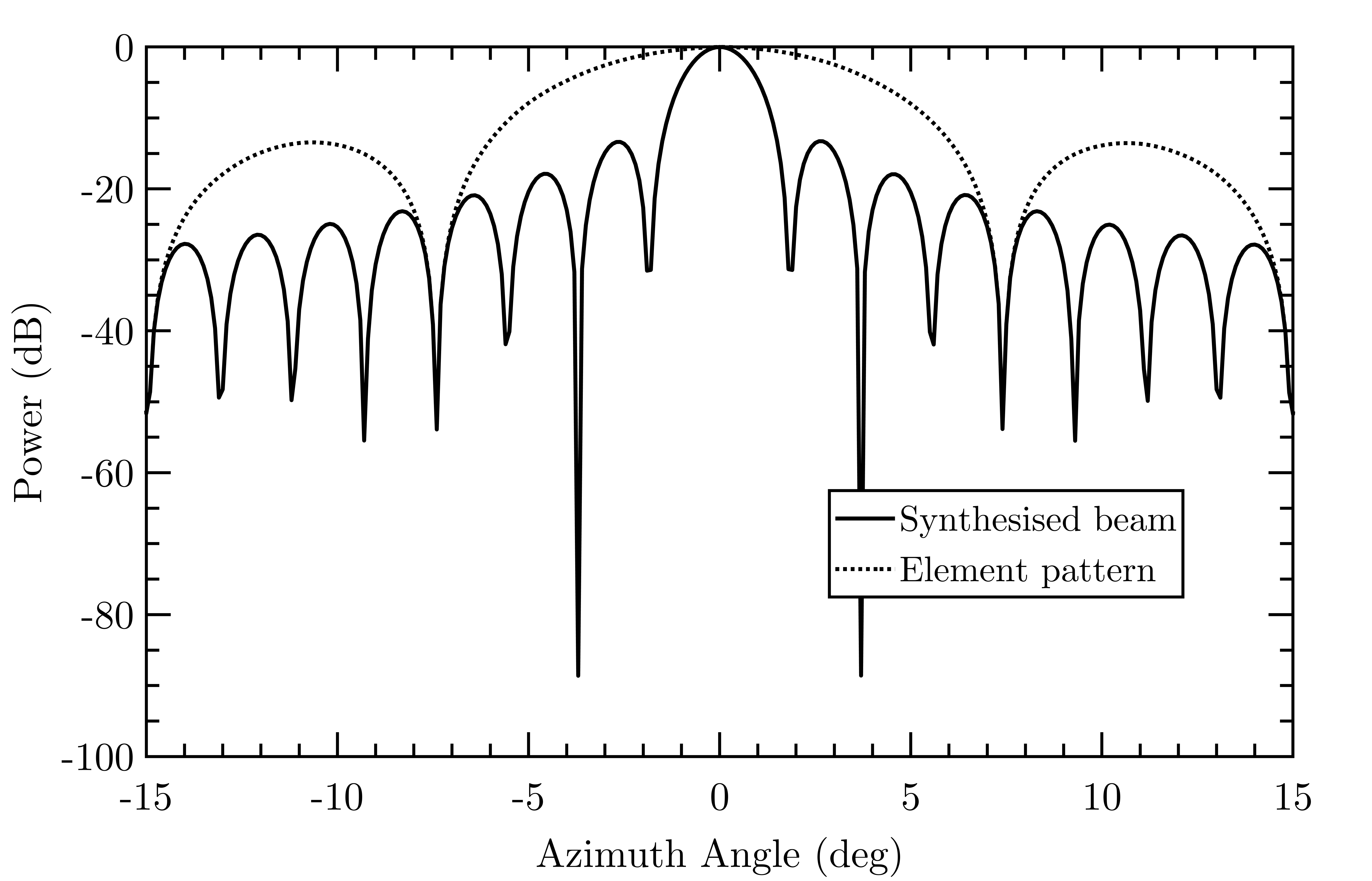}
  \caption{Antenna radiation pattern in the azimuth (AZ) plane, showing the CST-derived element pattern and the array pattern obtained from it by pattern multiplication.}
  \label{fig:pattern_az}
\end{figure}

\begin{figure}[h]
  \centering
  \includegraphics[width=\linewidth]{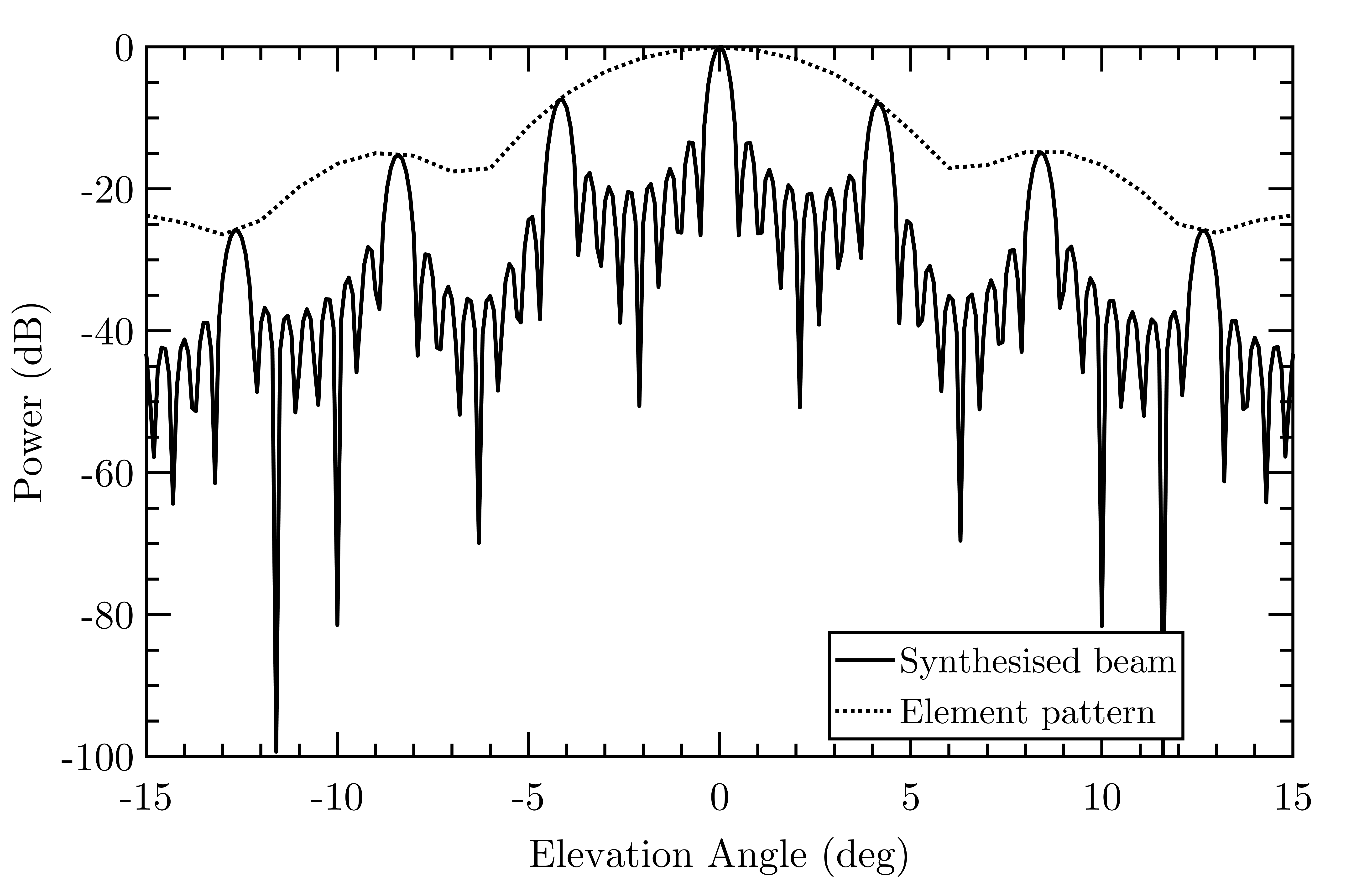}
  \caption{Element and array radiation patterns in the elevation (EL) plane.}
  \label{fig:pattern_el}
\end{figure}

The full array response was then synthesised using MATLAB's Phased Array System Toolbox~\cite{matlabphasedarray}, applying the standard array pattern-multiplication principle, in which the total array pattern is the product of the element factor and the array factor:
\[
S(\alpha, \epsilon) = S_e(\alpha, \epsilon) \times AF(\alpha, \epsilon),
\]
where the array factor $AF$ is computed analytically from the known element positions and steering phase. Pattern multiplication applied to the 32-element 1N sector currently in operational use gives the two-dimensional gain function $G(\alpha, \epsilon) = |S(\alpha, \epsilon)|^2$ (Figs.~\ref{fig:pattern_az} and~\ref{fig:pattern_el}). Both patterns are stored as gridded matrices and bilinearly interpolated at runtime: the element pattern scales each antenna's injected amplitude (Section~\ref{sec:synthesis}), while the array pattern underlies the analytical predictions of Section~\ref{sec:verification}.

The element pattern and the array factor are modelled separately, so other array configurations, including the full Northern Cross, can be modelled by recomputing only the array factor, without repeating the electromagnetic simulation.

\subsection{Validation Against a Cassiopeia~A Transit}

\begin{figure}[h]
  \centering
  \includegraphics[width=\linewidth]{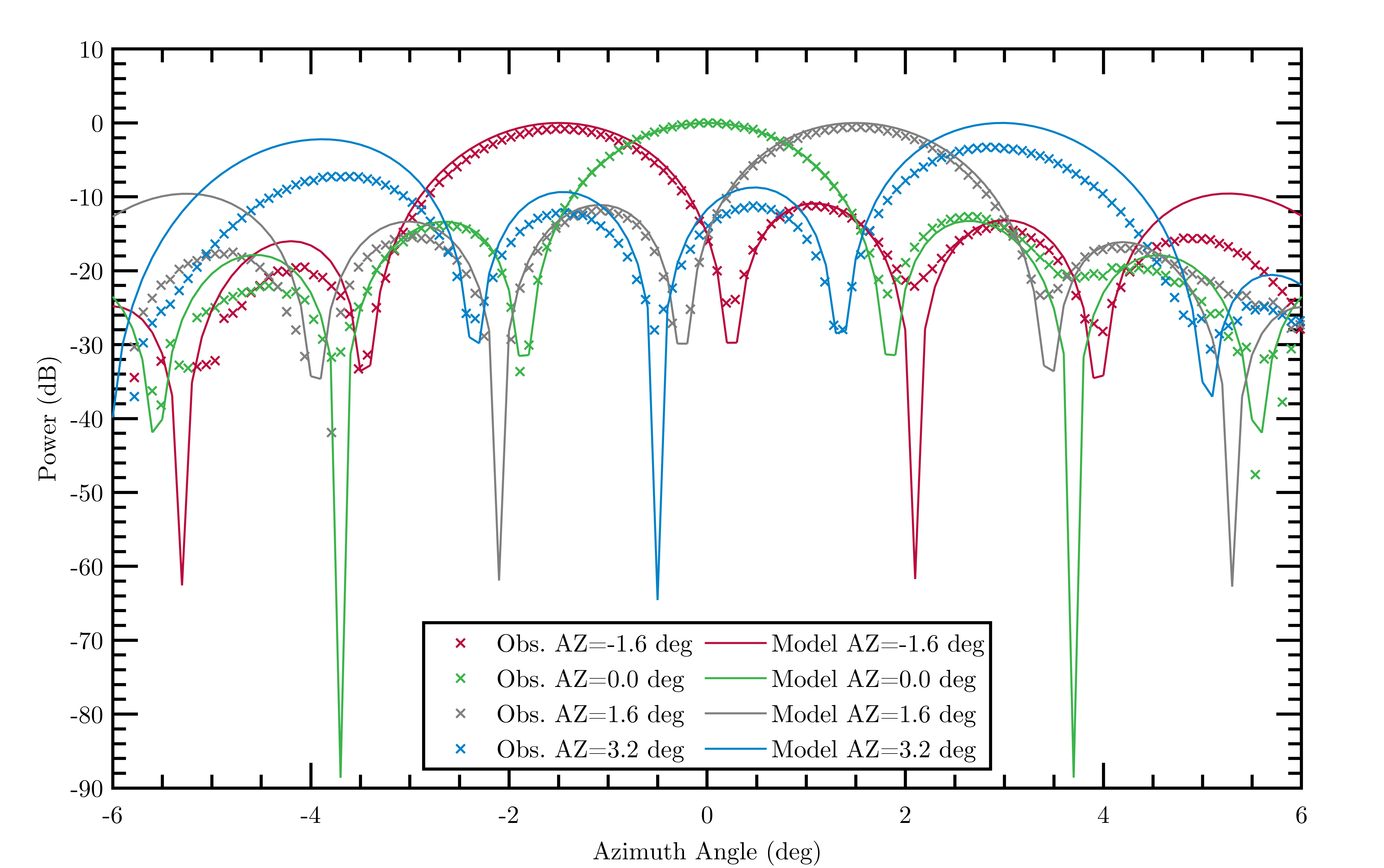}
  \caption{Validation of the simulated radiation pattern using beamformed data from a Cassiopeia~A transit. The measured response is compared with the modelled antenna gain profile. The model matches the measurement closely for beams near broadside.}
  \label{fig:pattern_validation}
\end{figure}

The simulated pattern was validated against the measured array response during a transit of Cassiopeia~A, a technique commonly used in radio astronomy to verify an instrument's effective beam pattern in situ~\cite{baars1973}. The observed power as a function of steered beam direction during the transit was compared with the predicted array response (Fig.~\ref{fig:pattern_validation}). This checks the antenna model against a real measurement, independently of the simulated signal chain.

Agreement is close for beams near broadside: the measured points track the modelled curve to within 0.1 dB over the main lobe and the first sidelobes. Deviations of $\sim$1--2 dB appear across the sidelobes of the beams steered farther out, and grow with steering angle: for the 3.2$^\circ$ beam the measured main-lobe peak sits $\approx$3 dB below the model, and the model's quantisation lobe near $-$3.7$^\circ$ is $\approx$5 dB stronger than measured. Quantisation lobes arise because steering weights are applied at the element level, so all 16 dipoles within an element share one discrete phase correction. They are therefore absent at broadside and grow with steering angle, unlike the grating lobes at ±4.2$^\circ$ (H-plane) and ±7.2$^\circ$ (E-plane), which are fixed by the array geometry. The mismatch in the quantisation lobe's exact position and strength likely reflects electromagnetic non-uniformities such as edge tapering across the parabolic cylinder. In the nulls the model reaches $-$60 dB and below while the measurements floor at $-$30 to $-$45 dB. Overall, the comparison supports the modelling approach, although beams far from broadside would benefit from further measurement.

\section{Scene Generation and Signal Synthesis}
\label{sec:synthesis}

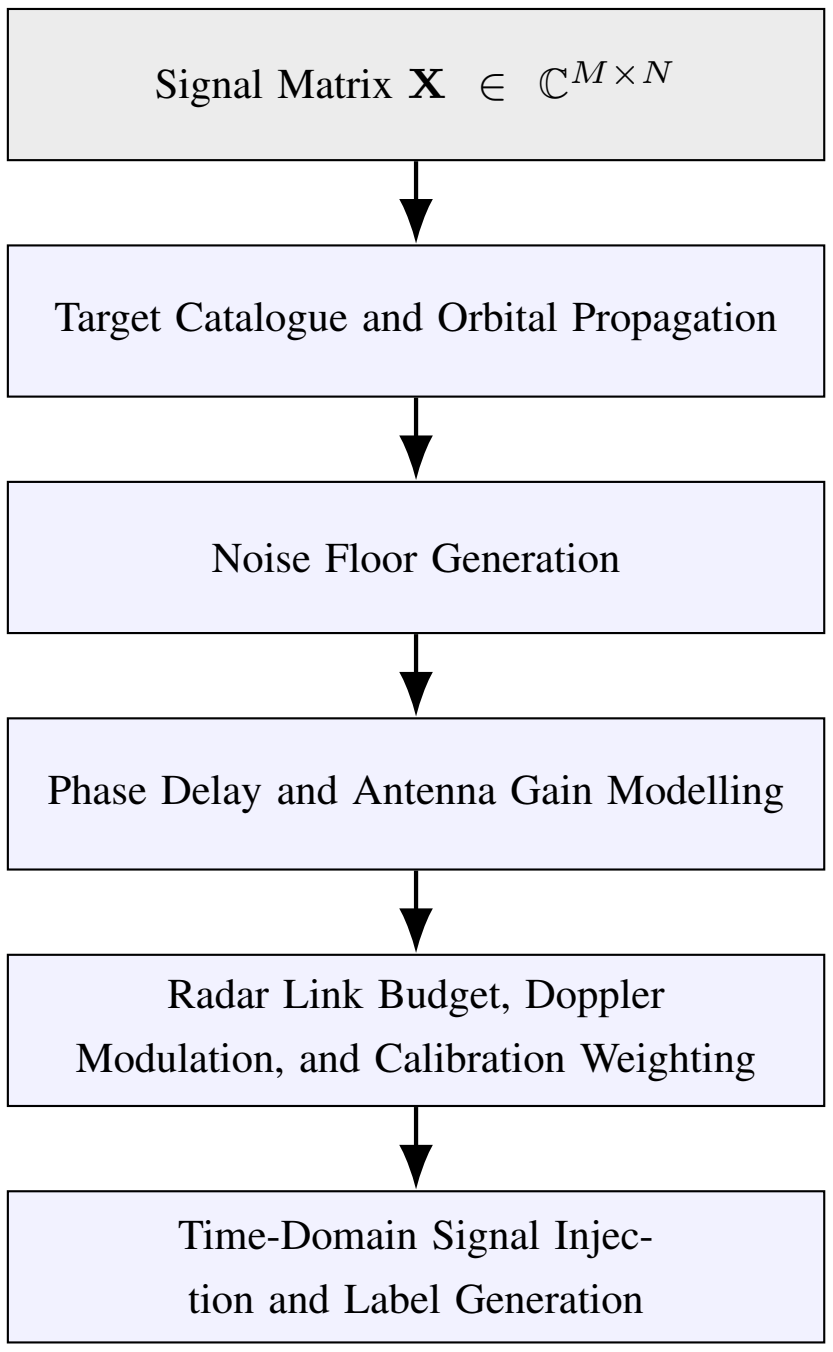
\begin{figure}[!b]
  \centering
  \begin{tikzpicture}[
  block/.style = {rectangle, draw, fill=blue!5, minimum width=5.4cm, minimum height=1.0cm, text width=5.1cm, text centered, font=\small},
  arrow/.style = {thick, -{Latex[length=3mm]}},
  node distance=0.55cm
]

\node[block, fill=gray!15] (matrix) {Signal Matrix $\mathbf{X} \in \mathbb{C}^{M \times N}$};
\node[block, below=of matrix] (target) {Target Catalogue and Orbital Propagation};
\node[block, below=of target] (noise) {Noise Floor Generation};
\node[block, below=of noise] (phasegain) {Phase Delay and Antenna Gain Modelling};
\node[block, below=of phasegain] (snrcal) {Radar Link Budget, Doppler Modulation, and Calibration Weighting};
\node[block, below=of snrcal] (injectlabel) {Time-Domain Signal Injection and Label Generation};

\draw[arrow] (matrix) -- (target);
\draw[arrow] (target) -- (noise);
\draw[arrow] (noise) -- (phasegain);
\draw[arrow] (phasegain) -- (snrcal);
\draw[arrow] (snrcal) -- (injectlabel);

\end{tikzpicture}
  \caption{High-level simulator pipeline showing the addition of specific physical properties to the complex signal matrix $\mathbf{X} \in \mathbb{C}^{M \times N}$ across $M$ antennas and $N$ time samples. Each stage adds one physical effect to the signal.}
  \label{fig:simulator_pipeline}
\end{figure}

Fig.~\ref{fig:simulator_pipeline} shows the simulator pipeline. This section describes each stage; the calibration weighting and the antenna gain pattern are covered in Sections~\ref{sec:architecture} and~\ref{sec:antenna_pattern}.

\subsection{Target Catalogue and Orbital Propagation}

Synthetic radar scenes begin with a catalogue of targets defined using real TLEs or user-defined orbital parameters, each specifying an object, its epoch, and RCS. The \texttt{Skyfield} library~\cite{2019ascl} propagates each object's trajectory and computes topocentric position relative to the radar receiver:

\[
(\alpha(t), \epsilon(t), R_\text{rx}(t), R_\text{tx}(t)) = \texttt{Skyfield}(\text{TLE}, t)
\]

giving azimuth $\alpha$, elevation $\epsilon$, and the receiver and transmitter ranges $R_\text{rx}$ and $R_\text{tx}$ as time series, computed at fixed intervals (typically 100 ms) and held constant between updates for signal synthesis. The duration of each simulated blob is

\[
T_\text{blob} = \frac{N_\text{samples}}{f_\text{sampling}},
\]

approximately $15.34$ s in our configuration, though both blob size and sampling rate are configurable. Each target's topocentric position is checked against the instrument's field of view; contributions outside the configured bounds are skipped, both to avoid unnecessary computation and to match realistic detection conditions.

\subsection{Noise Floor and Antenna-Level Initialisation}

Antenna streams are initialised with complex Gaussian white noise. For an array with $M$ antennas and $N$ time samples per antenna:

\begin{align}
x_m(t_n) &= \mathcal{N}\!\left(0, \tfrac{P_\text{noise}}{2}\right) + j \cdot \mathcal{N}\!\left(0, \tfrac{P_\text{noise}}{2}\right), \notag \\
         &\quad \text{for } m = 1,\dots,M;\; n = 1,\dots,N
\end{align}

where $\mathcal{N}(0, P_\text{noise}/2)$ is a zero-mean real normal distribution of variance $P_\text{noise}/2$, drawn independently for the in-phase and quadrature components, so the total noise power per complex sample is $P_\text{noise}$ with equal power in each. $P_\text{noise}$ is estimated from real receiver data as the mean of $|x|^2$ over a target-free recording, so it reflects the observed variance of digitised IQ signals. The synthetic noise model provides controlled, repeatable conditions for parameter sweeps and sensitivity studies; the simulator also supports empirical noise recordings from previous BIRALES observations, which preserve real-world gain variation, quantisation artefacts, and front-end spectral shaping when required.

\subsection{Phase Delay Modelling via Array Geometry}

For each antenna, the simulator computes a phasor representing the phase offset caused by its position in the array. For antenna $m$ and target direction $\hat{s}(t)$:

\[
\phi_m(t) = \exp\left( j \cdot \frac{2\pi f_0}{c} \cdot \vec{d}_m \cdot \hat{s}(t) \right)
\]

where $f_0$ is the carrier frequency, $c$ the speed of light, and $\vec{d}_m$ the displacement vector of antenna $m$ relative to the array phase centre.

\subsection{Radar Link Budget and Doppler Modulation}

Expected received power follows the bistatic radar equation:

\[
P_\text{rx}(t) = \frac{P_\text{tx} \cdot G_\text{tx} \cdot G_\text{rx}(t) \cdot \lambda^2 \cdot \sigma_b}{(4\pi)^3 \cdot R_\text{tx}(t)^2 \cdot R_\text{rx}(t)^2 \cdot L}
\]

where $f_0$ is the transmitted carrier frequency (Table~\ref{tab:system_params}), $\lambda = c/f_0$ the corresponding wavelength, $\sigma_b$ the target's bistatic radar cross-section, and $L$ the total system loss. The receive gain $G_\text{rx}(t) = G_\text{rx,peak} \cdot g(\alpha(t), \epsilon(t))^2$ combines the array's fixed peak (on-axis) gain with the direction-dependent pattern factor $g(\alpha, \epsilon) = |S_e(\alpha, \epsilon)| / \max |S_e| \in [0,1]$, the peak-normalised element field-amplitude pattern of Section~\ref{sec:antenna_pattern}. The element factor applies here, rather than the full array pattern, because every antenna stream carries the same element response; the array factor emerges from the per-antenna phases $\phi_m$ when the beamformer sums the antennas coherently.

Instantaneous SNR follows as

\[
\text{SNR}(t) = \frac{P_\text{rx}(t)}{P_\text{sys}} = \frac{P_\text{rx}(t)}{k_B T_\text{sys} B_\text{ENBW}}
\]

where $P_\text{sys}$ is the theoretical receiver noise power, distinct from the injected noise power $P_\text{noise}$ of (1); $k_B$ is Boltzmann's constant, $T_\text{sys}$ the system noise temperature, and $B_\text{ENBW} = 1.5B$ the Hann-window-equivalent noise bandwidth for a channel of nominal bandwidth $B$. Two bandwidths are relevant. Analytical predictions in Section~\ref{sec:verification} use the per-channel bandwidth after channelisation (Table~\ref{tab:system_params}), because the target's power is concentrated in a single channel at the detector. The injected signal, by contrast, is scaled using the full digitised bandwidth (85.4 kHz) present at the antenna. Their difference, $10\log_{10}(8192) \approx 39$ dB, is the processing gain of the polyphase filterbank (PFB) channeliser. Only the analytical predictions use this $T_\text{sys}$-based SNR; the injected noise level is set from receiver data (Section V-B).

\begin{table}[h]
\caption{Radar System Parameters}
\label{tab:system_params}
\tablefont
\centering
\begin{tabular}{ll}
\hline
Parameter & Value \\
\hline
Carrier frequency $f_0$ & 410.085 MHz \\
Wavelength $\lambda$ & 0.731 m \\
Transmit power $P_\text{tx}$ & 10 kW (40 dBW) \\
Transmit gain $G_\text{tx}$ (RFT Sardinia, 7 m dish) & 28.3 dBi \\
Receive gain $G_\text{rx,peak}$ (1N sector, 8 cylinders) & 44.0 dBi \\
Receive collecting area & 1411.8 m$^2$ \cite{Hickish2014} \\
Aperture efficiency $\eta$ (both apertures) & 0.75 \\
System noise temperature $T_\text{sys}$ & 86 K \cite{Hickish2014} \\
Total system loss $L$ & 2.0 dB \\
Digitised (pre-channelisation) bandwidth & 85.4 kHz \\
PFB channels & 8192 \\
Per-channel bandwidth $B$ & 10.4 Hz \\
\hline
\end{tabular}
\end{table}

Doppler shift follows the time derivative of the total bistatic path length:

\[
f_d(t) = -\frac{f_0}{c} \cdot \frac{d}{dt} \left[ R_\text{tx}(t) + R_\text{rx}(t) \right]
\]

\subsection{Time-Domain Signal Injection}

A baseband complex sinusoid is added to each antenna stream:

\begin{align*}
x_m(t) &= x_m(t) + A(t) \cdot \phi_m(t) \cdot \exp\left( j\, \theta(t) \right), \\
\theta(t) &= 2\pi \int_0^t f_d(\tau) \, d\tau
\end{align*}

where $A(t)$ is the instantaneous amplitude from the radar equation, $\phi_m(t)$ the per-antenna geometric phasor defined above, and $\theta(t)$ the phase accumulated from the time-varying Doppler shift $f_d(t)$. The integral is needed because $f_d$ changes throughout the transit.

\subsection{Label Generation for Supervised Learning}

For each injected target, a time--frequency bounding box is recorded, comprising global start/end visibility times $[t_\text{min}, t_\text{max}]$; overall Doppler span $[f_\text{min}, f_\text{max}]$; per-blob local time/frequency intervals; a blob identifier; and metadata including NORAD ID, RCS, elevation, and theoretical SNR. Labels are therefore available both per blob, as in real-time processing, and for the full track when it spans several blobs. All beams are generated from the same trajectory, so the labels are also consistent across beams, as required by detectors that process all beams jointly.

\section{Verification}
\label{sec:verification}

\begin{figure*}[!t]
  \centering
  \includegraphics[width=0.92\textwidth]{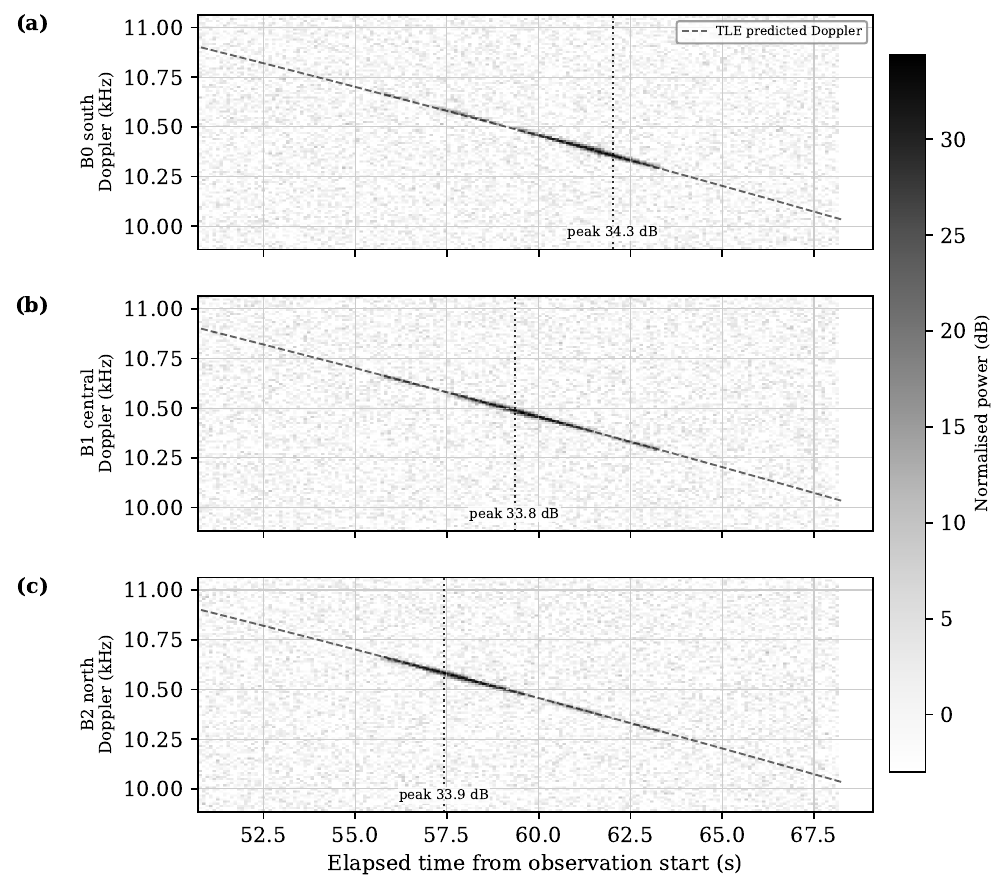}
  \caption{Channelised spectrogram of the N--S 3-beam transit used for the radar-equation and pointing checks below: (a) B0 south, (b) B1 central, (c) B2 north, with the TLE-predicted Doppler track overlaid (dashed, extended beyond the plotted power data) and each beam's peak marked (dotted). The peaks occur in declination order: (c), then (b), then (a).}
  \label{fig:t03_spectrogram}
\end{figure*}

\begin{figure}[!t]
  \centering
  \includegraphics[width=\linewidth]{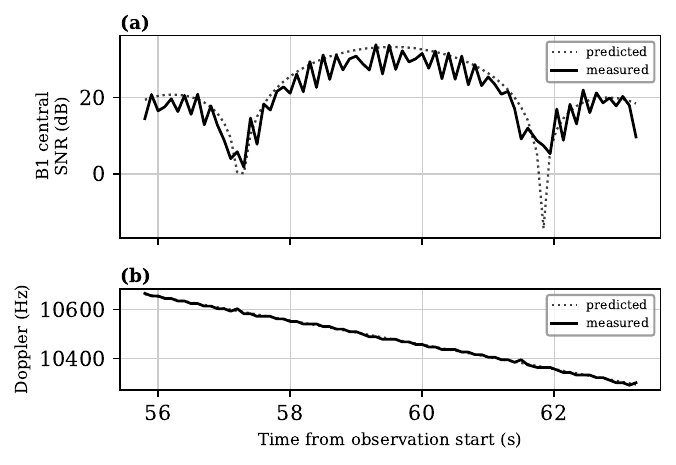}
  \caption{Predicted vs. measured SNR and Doppler for the central beam of the N--S 3-beam layout; main-lobe agreement is the quantity of interest here, so one beam suffices. (a) SNR, pattern-inclusive prediction (dotted) vs. measured (solid); (b) Doppler, predicted (dotted) vs. measured (solid).}
  \label{fig:t03_snr}
\end{figure}

\begin{figure}[!t]
  \centering
  \includegraphics[width=\linewidth]{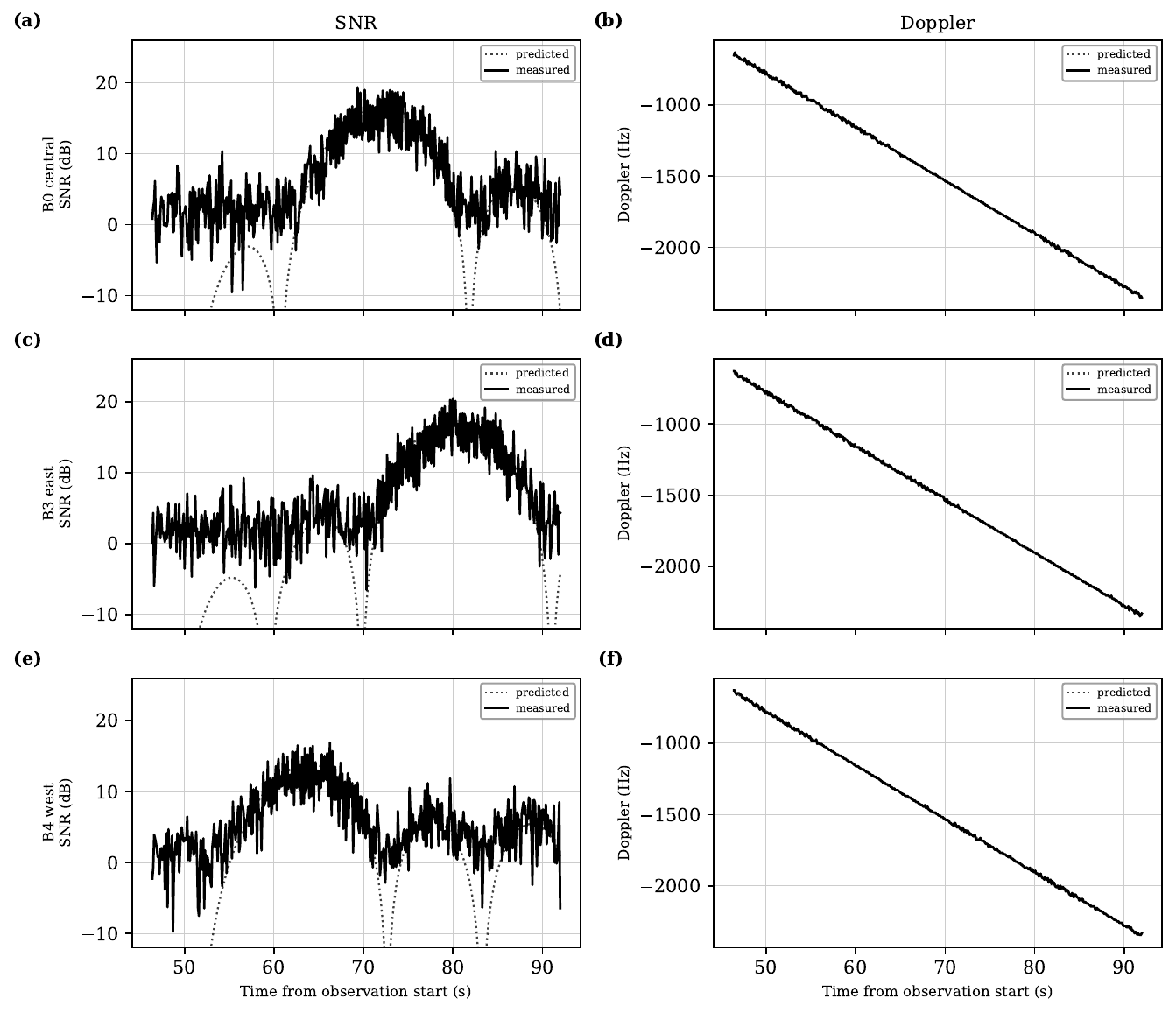}
  \caption{Predicted vs. measured SNR and Doppler for the E--W 3-beam layout, one row per beam: (a)-(b) B0 central; (c)-(d) B3 east; (e)-(f) B4 west. The predicted curve is plotted over every sample within the field of view, including the deep, narrow nulls in each beam's own array factor; no samples are excluded. Measured SNR does not follow predicted down into these nulls because no measurement can resolve a null deeper than the noise floor itself.}
  \label{fig:t04_snr}
\end{figure}

\begin{figure*}[!t]
  \centering
  \includegraphics[width=\textwidth]{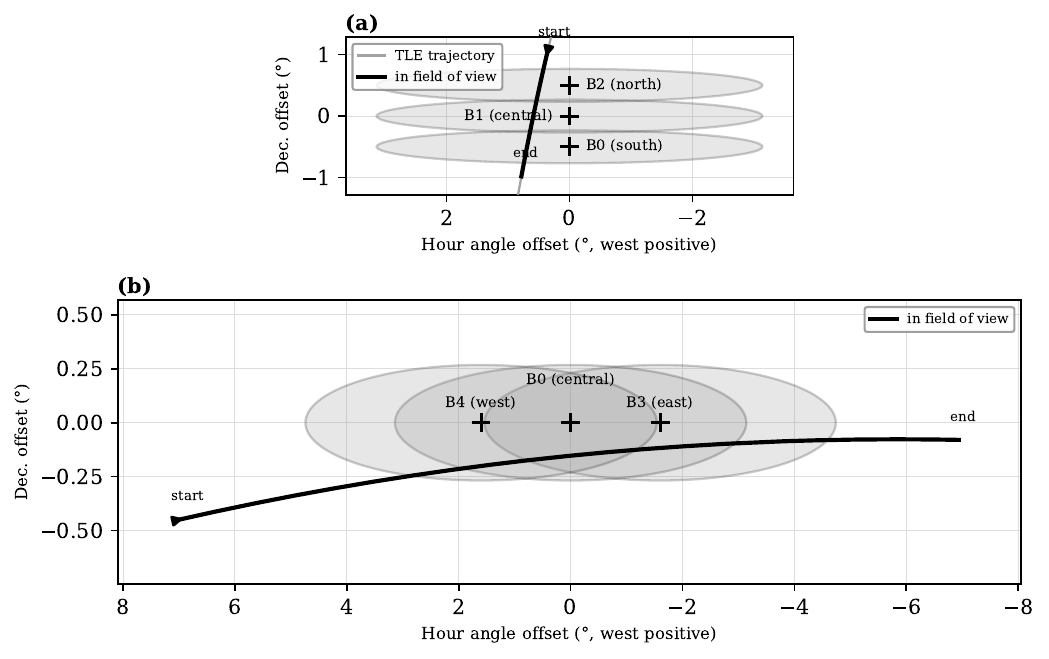}
  \caption{Beam footprints (ellipses) and satellite trajectory in field-of-view coordinates (hour angle offset from meridian, declination offset from the reference declination): (a) N--S 3-beam layout, OPS 4682 DEB, illuminated in the order B2 (north), B1 (central), B0 (south); (b) E--W 3-beam layout, GLOBALSTAR M015, illuminated in the order B4 (west), B0 (central), B3 (east). The bold segment of each trajectory marks where the target is in the field of view.}
  \label{fig:fov_geometry}
\end{figure*}

We verify the simulator's signal chain quantitatively at each stage. Each test compares simulator output against an external reference or against what physical theory predicts directly. BIRALES can form up to 32 simultaneous beams; for clarity, the tests below use three beams aligned along the north–south (N–S) and east–west (E–W) directions (Figs.~\ref{fig:t03_spectrogram}--\ref{fig:fov_geometry}).

\subsection{Orbital Propagation}

The simulator's propagation, based on the Simplified General Perturbations 4 (SGP4) model, was cross-checked against a reference dataset of simulated bistatic radar transits, produced by a separate orbital and signal simulator developed by the Politecnico di Milano group~\cite{montaruli2022} and seeded from the same TLEs used here. These reference data are used only for comparison and never enter the injection chain. The transits span debris fragments, spent rocket bodies and intact payloads, with perigees of 319--1601 km and inclinations of 51$^\circ$--100$^\circ$. Across them, propagated Doppler and angular position agreed with the reference to a root-mean-square error (RMSE) of 0.008--2.65 Hz and 0.0025--0.022$^\circ$, respectively, well within the pass thresholds of 10 Hz and 0.05$^\circ$.\footnote{The 10 Hz Doppler threshold is approximately one 10.4 Hz PFB channel (Table~\ref{tab:system_params}); the 0.05$^\circ$ angular threshold is one tenth of the 0.5$^\circ$ N--S beam spacing used in these tests.} This cross-check compares two separately developed implementations on propagated position and Doppler alone.

\subsection{Injected-Signal Detectability}

The next test checks whether an injected target can be found blindly in the simulator output. This is needed because the following accuracy checks measure power at locations already known to contain the target. A target on the orbit of catalogued object SCN 48621 (sun-synchronous, $\approx$490 km), with a chosen radar cross-section of 1 m$^2$, was injected into pure receiver noise and searched for, with no prior knowledge of its time or frequency beyond a coarse search window, by an independent detector that applies a short-time Fourier transform directly to the simulator's raw multi-antenna output and incoherently sums the per-antenna power spectra. Across 20 independent noise realisations (same target, geometry, and SNR; only the noise seed varied), the target was detected in every test. Doppler error between the detected frequency and the TLE-interpolated value at the detected epoch was 20.2 $\pm$ 6.5 Hz (range 10.3--30.9 Hz), well inside the 50 Hz pass threshold.\footnote{The 50 Hz Doppler threshold is more than double the detector's $\approx$21 Hz short-time Fourier transform bin width, which is distinct from the 10.4 Hz PFB channel width of Table~\ref{tab:system_params} since this check does not use the PFB.}

This blind check operates directly on the raw multi-antenna signal, without beamforming or channelisation. The detection confirms that the injected signal is present at the expected Doppler. BIRALES detects targets differently in operation: a single element's signal is far too weak on its own, the per-element SNR at this test's link budget being $-21.4$ dB across the full 85.4 kHz digitised band. The blind detector still finds it because its own short-time Fourier transform concentrates the narrowband echo into a $\approx$21 Hz bin, worth $\approx$36 dB, with the incoherent sum across elements adding a few decibels more. Operationally the gain comes from elsewhere: combining the elements coherently (beamforming) contributes $10\log_{10}(32) = 15.1$ dB and concentrating each target's narrow bandwidth into a single $\sim$10 Hz channel (channelisation) a further $10\log_{10}(8192) = 39.1$ dB, 54.2 dB in total for a representative on-axis case. 

Fig.~\ref{fig:t03_spectrogram} shows the channelised spectrogram of each beam for the N–S transit used in the following checks: OPS 4682 DEB (SCN 38456), a near-polar fragment at $\approx$1267 km. The target appears as a bright track crossing each beam in turn, brightening and fading with the beam pattern, with brief dips where it crosses a null.

\subsection{Radar Equation and Calibration}

Beyond recovering the target's position in time and frequency, the signal chain must also reproduce its amplitude. The prediction is the radar-equation SNR, including each beam's direction-dependent gain along the target's trajectory. It is computed continuously and compared against every measured sample across each transit, for the central beam of the N--S 3-beam layout and for all three beams of the E--W 3-beam layout, which uses GLOBALSTAR M015 (SCN 25308, $i = 52^\circ$, $\approx$1924 km); see Figs.~\ref{fig:t03_snr} and~\ref{fig:t04_snr}. Each target's orbit comes from its TLE. The radar cross-sections are simulation settings chosen for these tests: 10 m$^2$ for the N--S target and 1 m$^2$ for the E--W target. Neither value is the actual radar cross-section of the object named. A different value would shift the measured and predicted curves equally, leaving the residual between them unchanged.

Across both layouts the measured SNR follows the prediction closely. Over the full in-field-of-view window the residual (measured minus predicted) has mean $-2.1$ to $+0.1$ dB and RMSE 2.9--3.8 dB per beam ($n = 74$--302 samples per beam, restricted to samples where the prediction is above the noise floor); over the samples within 3 dB of each beam's own peak predicted SNR it is $-3.0$ to $-1.0$ dB with RMSE 2.8--4.0 dB ($n = 20$--94 samples per beam). The prediction assumes the target's power arrives in a single channel. At these Doppler rates the tone crosses roughly three PFB channels during one integration, so the channel that is read holds only part of it. The mean Doppler residual over the in-field-of-view samples is $-0.9$ to $-0.4$ Hz per beam. The reciprocal calibration weighting of Section~\ref{sec:architecture}-\ref{sec:calibration} was checked by the same comparison: disabling it cost 3.5 $\pm$ 0.4 dB of channelised SNR across all three N--S beams, which confirms that the weighting and the beamformer's own coefficients cancel as intended.

\subsection{Multi-Beam Pointing}

The multi-beam pointing implementation was tested using the N--S 3-beam layout: the simulated target illuminated the three beams in strict declination order, with no out-of-order or simultaneous peaks, at peak SNRs of 33.8--34.3 dB. The declination order is visible in Fig.~\ref{fig:t03_spectrogram}'s peak markers: north (c) leads central (b) by 1.9 s, which leads south (a) by 2.7 s, as expected. Beam-illumination order also matters operationally. For catalogued objects the observed sequence is compared against the orbit predicted from a TLE, which confirms that the illumination matches expectation; for uncatalogued or non-cooperative objects there is no such prediction, so the same sequence instead feeds initial orbit determination~\cite{montaruli2022}.

Fig.~\ref{fig:fov_geometry} shows the geometry behind the two pointing checks: beam footprints and the target's trajectory, for two cases: (a) the N--S layout and (b) the E--W layout. N--S beams are stacked in declination and crossed one at a time; E--W beams sit side by side at the same declination and are crossed in one continuous sweep.

The test was repeated for the E–W layout (Figs.~\ref{fig:t04_snr} and~\ref{fig:fov_geometry}b) using the GLOBALSTAR M015 transit from Section VI-C. The target crossed the beams in hour-angle order (west, central, then east), at peak SNRs of 16.9--20.4 dB. West--central and central--east separations were 3.1 s and 10.6 s respectively. The order holds even though the beams overlap in hour angle at this declination ($\approx$74.5$^\circ$).

\section{Scope and Limitations}
\label{sec:limitations}

Apart from the antenna-pattern check against a Cassiopeia A transit (Section IV-C), validation in this work uses simulated references and theoretical predictions rather than real BIRALES observations. Synthetic references provide exact ground truth for checking each processing stage separately, which real observations cannot.

The signal model also includes several simplifications. Target RCS is a constant scalar per injection, so aspect-dependent variation and scintillation are not modelled. Ionospheric propagation effects on phase and Doppler, non-negligible at BIRALES's UHF carrier, are not included. The default noise is white Gaussian, with no radio-frequency interference or time variation, although recorded BIRALES noise can be used instead (Section V-B). None of these affect the verification results, but they should be considered when using the simulator's output as a stand-in for the full statistical variability of real detections.

This study also does not address end-to-end detection performance (e.g., probability of detection as a function of SNR); the focus here is the fidelity of the simulated signal itself.

\section{Conclusion}
\label{sec:conclusion}

We have presented a radar signal simulator that generates antenna-level complex voltages for synthetic LEO targets and injects them into a real-time radar processing pipeline.

The simulator was developed for BIRALES and incorporates its phased-array geometry, CST-derived radiation patterns, and calibration model. Verification shows propagated Doppler and angle agreeing with a separately developed simulator to within 2.65 Hz and 0.022$^\circ$, SNR within 3 dB of the radar-equation prediction at each beam's peak, and correct beam order for both N–S and E–W layouts. The simulator is already being used to test the BIRALES processing chain during its development.

It can also generate large labelled datasets for supervised learning, including multi-beam detection, which is the subject of a companion study in preparation. Its calibration handling and array model make it suitable as a testbed for planned BIRALES upgrades.

Future work includes cross-validation against real BIRALES observations, an evaluation of detection performance, integration with direction-of-arrival estimation, orbit determination from simulated echoes for full end-to-end tracking-pipeline validation, and support for additional radar modes including pulsed waveforms. 

\section*{Data Availability}
The simulator's source code is planned for public release. Verification data and results presented in this study are available from the corresponding author upon reasonable request.

\section*{Acknowledgment}
\textit{AI Disclosure:} The text of this manuscript was drafted and revised with the assistance of an AI writing tool (Claude, Anthropic), based on the authors' own results and direction. The authors take full responsibility for, and stand behind, all content, results, and conclusions presented.

\bibliographystyle{IEEEtaes}
\bibliography{references}

\end{document}